\pdfoutput=1
\documentclass{article}

\usepackage{arxiv}
\usepackage[utf8]{inputenc}
\usepackage[T1]{fontenc}
\usepackage{amsmath}
\usepackage{amssymb}
\usepackage{graphicx}
\usepackage{booktabs}
\usepackage{caption}
\usepackage[numbers,square,sort&compress]{natbib}
\usepackage[colorlinks,citecolor=blue,urlcolor=red]{hyperref}

\title{Average Hazard with Survival Weight in Observational Studies: Analytic Variance Estimation under Inverse Probability of Treatment Weighting}

\author{
    Hong~Xiong \\
    Department of Biostatistics, Epidemiology and Informatics\\
    Perelman School of Medicine, University of Pennsylvania\\
    Philadelphia, PA, USA \\
    \And
    Xiang~Meng \\
    Department of Data Science\\
    Dana-Farber Cancer Institute\\
    Boston, MA, USA \\
    \And
    Jean~M~Connors \\
    Department of Hematologic Oncology\\
    Dana-Farber Cancer Institute\\
    Boston, MA, USA \\
    \And
    Deb~Schrag \\
    Department of Medicine\\
    Memorial Sloan Kettering Cancer Center\\
    New York, NY, USA \\
    \And
    Hajime~Uno\thanks{Corresponding author: huno@ds.dfci.harvard.edu} \\
    Department of Data Science\\
    Dana-Farber Cancer Institute\\
    Boston, MA, USA \\
}

\date{}

\renewcommand{\headeright}{Preprint, not peer reviewed}
\renewcommand{\undertitle}{Preprint. This version has not been peer reviewed.}
\renewcommand{\shorttitle}{Analytic Variance Estimation for IPTW AH}

\hypersetup{
pdftitle={Average Hazard with Survival Weight in Observational Studies: Analytic Variance Estimation under Inverse Probability of Treatment Weighting},
pdfauthor={Hong Xiong, Xiang Meng, Jean M Connors, Deb Schrag, Hajime Uno},
}

\begin{document}

\maketitle

\baselineskip=15pt

\begin{abstract}
The average hazard with survival weight (AH) summarizes a time-to-event distribution over a prespecified window $[0,\tau]$ and is interpretable as an average person-time incidence rate. In observational studies, AH can be estimated from confounding-adjusted survival curves and reported as group-specific AHs and their contrasts, including the difference (DAH) and ratio (RAH). Despite this appealing interpretation and the feasibility of combining AH with inverse probability of treatment weighting (IPTW), uncertainty quantification for IPTW-based AH analyses has currently relied on the bootstrap, which can be computationally burdensome and inconvenient for routine use. 
We derive analytic variance estimators for IPTW-based estimators of AH under right censoring. AH is estimated by plugging IPTW-adjusted survival curve estimators into the AH functional, and DAH and RAH are obtained as the difference and ratio of the resulting AH estimates, respectively. Variance estimators for DAH and log RAH are derived using influence function theory and the delta method, accounting for the sampling variability associated with propensity score estimation.
In simulations focused on log RAH, the proposed analytic standard errors closely track empirical Monte Carlo variability, with slight undercoverage at smaller sample sizes and improved performance as sample size increased. 
In the CANVAS preference-cohort application, analytic confidence intervals were narrower than the corresponding bootstrap intervals, and both approaches yielded the same qualitative conclusion for the treatment comparison. These results provide a fast, fully analytic inference procedure for IPTW-based AH analyses, facilitating routine reporting of clinically interpretable hazard-scale summaries for censored time-to-event outcomes.
\end{abstract}


\section{Introduction}

The hazard ratio (HR) from Cox’s proportional hazards model has been the dominant summary of treatment effects for time-to-event outcomes~\cite{Cox:1972un}.
While the HR is familiar and efficient under proportional hazards, its interpretation can be challenging when the proportional hazards assumption does not hold \cite{Hernan2010-fc,Royston:2011ci,Royston:2013ho,Uno:2014ii,Uno:2015ip}.
In such settings, the Cox model no longer corresponds to a single, time-invariant contrast, and the resulting estimate may depend on study features such as the censoring distribution, limiting interpretability and generalizability \cite{Kalbfleisch1981-xo,Struthers:1986uy,Lin:1989vg,Horiguchi2019-xc}.
To avoid reliance on proportional hazards while retaining a hazard-based contrast, the average hazard ratio (aHR) has been proposed as a weighted average of time-specific hazard ratios~\cite{Kalbfleisch1981-xo,Xu:2000kja,Schemper:2009uk,Cortes-Martinez2021-ac}. 
However, these approaches do not directly convey group-specific absolute risk or event-rate summaries, which are often needed to interpret clinical importance of the resulting HR or aHR \cite{Uno2023-sm,Qian2025-bd}.

These limitations have motivated alternative approaches that quantify treatment effects through contrasts of well-defined population parameters, such as the cumulative incidence probability at a clinically meaningful time point, the restricted mean survival time (RMST), and the median survival time~\cite{Uno:2014ii,Chappell:2016dm}.
These parameters are functionals of the event-time distribution and, by definition, do not depend on the study-specific censoring time distribution.
Under appropriate censoring assumptions and sufficient follow-up, the between-group contrast based on them can be estimated nonparametrically without imposing the proportional hazards assumption.
Moreover, the availability of group-specific parameters allows treatment effects to be expressed in both absolute and relative terms, consistent with general recommendations for reporting treatment effects~\cite{annals,Hopewell2025-sc}.
Presenting both types of contrasts facilitates the assessment of the clinical relevance of the treatment effect.
Among these approaches, RMST has gained substantial attention and is increasingly used in clinical research~\cite{Royston:2011ci,Royston:2013ho,Uno:2014ii,Uno:2015ip}.
More recently, the average hazard with survival weight (AH) has been introduced as another population parameter that summarizes the event-time distribution on the hazard scale and has a clear interpretation as a person-time incidence rate over a specified time window \citep{Uno2023-sm,Uno2024-lg,Qian2025-bd}.

AH is defined on the hazard scale. 
Specifically, for a truncation time $\tau$, AH is defined as
\begin{equation}
\eta(\tau)
= \frac{\int_{0}^{\tau} h(u)S(u)\,du}{\int_{0}^{\tau} S(u)\,du}
= \frac{E\{I(T\le \tau)\}}{E\{T \wedge \tau\}},
\label{eq:AH}
\end{equation}
where $T$ is the event time with hazard $h(\cdot)$ and survival $S(\cdot)$, $I(\cdot)$ is an indicator function, and $x\wedge y=\min(x,y)$.
Because $\eta(\tau)$ is measured in ``events per person-time,'' it has an intuitive interpretation as an average event rate over the window $[0,\tau]$.
The definition also clarifies its relationship to the conventional person-time incidence rate, while targeting an estimand indexed by a fixed time horizon rather than a study-specific censoring pattern~\cite{rothman2008modern}.
For comparing two groups ($k=0,1$), AH yields both an absolute contrast (difference in AH; DAH) and a relative contrast (ratio of AH; RAH), each expressible as a functional of the corresponding survival functions:
\begin{equation}
\eta_1(\tau)-\eta_0(\tau)
=
\frac{1-S_1(\tau)}{\int_0^\tau S_1(u)\,du}
-
\frac{1-S_0(\tau)}{\int_0^\tau S_0(u)\,du},
\label{eq:DAH}
\end{equation}
and
\begin{equation}
\eta_1(\tau)/\eta_0(\tau)
=
\left\{\frac{1-S_1(\tau)}{1-S_0(\tau)}\right\}
\left\{\frac{\int_0^\tau S_0(u)\,du}{\int_0^\tau S_1(u)\,du}\right\}.
\label{eq:RAH}
\end{equation}
Despite similar terminology, the RAH in \eqref{eq:RAH} is distinct from the aHR~\cite{Kalbfleisch1981-xo}.
In randomized trials, nonparametric inference for DAH and RAH can be obtained by substituting Kaplan--Meier estimators into \eqref{eq:DAH}--\eqref{eq:RAH}, with software support available~\cite{Uno2023-sm,survAHrepo}.
AH is also closely related to RMST and cumulative incidence probability; in particular, $\eta(\tau)$ can be written as the ratio of cumulative incidence at $\tau$ to RMST truncated at $\tau$, which often makes it less sensitive to the precise choice of $\tau$ than either component alone~\cite{Uno2024-lg}.

To use AH for comparative effectiveness research (CER) with observational data, confounding must be addressed because treatment assignment is not randomized.
Since DAH and RAH are determined entirely by the group-specific survival functions, one practical strategy is to estimate confounding-adjusted survival curves and then map them to AH-based summaries.
Xiong et al.~\cite{Xiong2025-bi} investigated this approach by combining AH with several commonly used adjustment methods for survival outcomes (including standardization, propensity-score-based approaches, empirical likelihood, and augmented weighting), and evaluated performance via simulations and an observational application.
Because analytic variance formulas were not uniformly available across the adjustment procedures considered, inference in that study relied on the bootstrap for all methods~\cite{Xiong2025-bi}.
Although broadly applicable, the bootstrap can be computationally burdensome, especially when the adjustment procedure requires repeated estimation of propensity scores, construction of weights, and refitting of survival models.
Moreover, for measures defined at a truncation time $\tau,$ even when nonparametric estimation is feasible in the original sample, it may not be feasible in some bootstrap samples because the largest observed time in those samples falls short of $\tau.$

In this paper, we focus on inverse probability of treatment weighting (IPTW), a widely used approach in CER that targets marginal (population-average) estimands by creating a weighted pseudo-population in which baseline covariates are balanced across treatment groups.
Recent work has developed analytic variance estimation for IPTW-adjusted Nelson--Aalen estimators with an estimated propensity score, including extensions to competing risks~\cite{Deng2025-tl}.
Related developments have provided analytic variance procedures for IPTW-based inference for RMST~\cite{Conner2019-pe}.
However, corresponding analytic variance results for IPTW-based inference on AH and its contrasts (DAH and RAH) have not been well established.

Our goal is to provide a practical, fully analytic workflow for IPTW-based AH analyses that can replace routine bootstrapping in common use cases.
Specifically, we (i) derive an influence-function representation for the IPTW estimator of $\eta(\tau)$ when $\hat S(t)$ is obtained via a cumulative hazard estimate $\hat\Lambda(t)$, (ii) construct an implementable influence function based variance estimator that incorporates uncertainty from estimating the propensity score model, and (iii) obtain delta-method standard errors and confidence intervals for DAH and for RAH on the log scale.
To assess performance, we conduct simulations based on data from the CANVAS preference cohort, in which patients declined randomization and chose their treatment. We evaluate bias, agreement between analytic standard errors and empirical Monte Carlo standard deviations, and confidence interval coverage.
We then illustrate the proposed approach using the preference cohort of the CANVAS study, which compared direct oral anticoagulants (DOAC) with low-molecular-weight heparin (LMWH) among patients with cancer after an initial venous thromboembolism event~\cite{Schrag2023-ym}.
In this example, we compare analytic and bootstrap confidence intervals for the group-specific AHs (events per person-time), DAH, and RAH, and show that the analytic procedure supports clinically interpretable reporting of absolute AH without requiring resampling.

\section{Methods}
\label{sec:method}

\subsection{Notation and target estimands}

The AH, DAH, and RAH estimands are defined in
Equations~\eqref{eq:AH}--\eqref{eq:RAH}. For $k=0,1$, let
$S_k(t)$ denote the marginal survival function if treatment
$k$ were assigned to the study population, and let
$\Lambda_k(t)=-\log S_k(t)$. At a prespecified truncation
time $\tau>0$, the group-specific AH is
\begin{equation}
\eta_k(\tau)=\frac{1-S_k(\tau)}{I_k(\tau)},
\qquad
I_k(\tau)=\int_0^\tau S_k(u)\,du.
\label{eq:method-ah}
\end{equation}
Let $\delta(\tau)=\eta_1(\tau)-\eta_0(\tau)$ denote DAH,
and let $\mathrm{RAH}(\tau)=\eta_1(\tau)/\eta_0(\tau)$.
For inference on RAH, write
\[
\theta(\tau)=\log\{\mathrm{RAH}(\tau)\}
=\log\eta_1(\tau)-\log\eta_0(\tau).
\]

Let $O_i=(\tilde T_i,\Delta_i,A_i,X_i^T)^T$,
$i=1,\ldots,n$, be independent and identically distributed
observations, where $\tilde T_i=\min(T_i,C_i)$,
$\Delta_i=I(T_i\le C_i)$, $A_i\in\{0,1\}$ is the treatment
indicator, and $X_i$ is the vector of baseline covariates.
Here $T_i$ and $C_i$ are the event and censoring times.
Let $Z_i=(1,X_i^T)^T$ and define
\[
Y_i(t)=I(\tilde T_i\ge t),
\qquad
N_i(t)=\Delta_i I(\tilde T_i\le t).
\]

We assume consistency, conditional exchangeability given
$X_i$, positivity, and a correctly specified logistic propensity score model. Within treatment groups, we assume that censoring is
independent of the event time and does not depend on the adjustment covariates. In the simulation study, we assess sensitivity to this assumption by allowing covariate-dependent censoring in one of three censoring patterns. We impose the regularity conditions of Wei~\citep{Wei2008}
for the cumulative-hazard expansions. We also require $I_k(\tau)>0$ and
$1-S_k(\tau)>0$. 

\subsection{IPTW estimation of AH and its contrasts}

We use a logistic propensity score model,
\[
e_i(\beta)=\Pr(A_i=1\mid X_i)
=g(\beta^T Z_i),
\qquad
g(x)=\frac{\exp(x)}{1+\exp(x)}.
\]
Let $\beta$ denote the true coefficient vector and
$\hat\beta$ its maximum likelihood estimator.
For a coefficient vector $b$, define the IPTW weights
\[
w_{i1}(b)=\frac{A_i}{g(b^TZ_i)},
\qquad
w_{i0}(b)=\frac{1-A_i}{1-g(b^TZ_i)},
\]
and the empirical weighted risk-set mean
\[
R_k^{(0)}(t,b)
=
n^{-1}\sum_{i=1}^nY_i(t)w_{ik}(b),
\qquad k=0,1.
\]

The weighted Nelson--Aalen estimator \citep{Wei2008} is
\begin{equation}
\hat\Lambda_k(t,\hat\beta)
=
\int_0^t
\frac{n^{-1}\sum_{i=1}^n
w_{ik}(\hat\beta)dN_i(u)}
{R_k^{(0)}(u,\hat\beta)}.
\label{eq:method-lambda}
\end{equation}
The survival estimator is
$\hat S_k(t)=\exp\{-\hat\Lambda_k(t,\hat\beta)\}$, and the
corresponding IPTW AH estimator is
\begin{equation}
\hat\eta_k(\tau)
=
\frac{1-\hat S_k(\tau)}{\hat I_k(\tau)},
\qquad
\hat I_k(\tau)=\int_0^\tau\hat S_k(u)\,du.
\label{eq:method-ah-est}
\end{equation}
The corresponding contrast estimators are
\[
\hat\delta(\tau)=\hat\eta_1(\tau)-\hat\eta_0(\tau),
\qquad
\hat\theta(\tau)=\log\hat\eta_1(\tau)-\log\hat\eta_0(\tau),
\]
with
$\widehat{\mathrm{RAH}}(\tau)=\exp\{\hat\theta(\tau)\}$. Integrals with respect to time are evaluated as step-function integrals up to $\tau$.

\subsection{Influence-function representation}

We first obtain the influence-function representation of the weighted cumulative hazard, accounting for propensity score estimation, and then propagate it through the log-AH functional.

\paragraph{Propensity score and cumulative-hazard expansions.}

Under standard regularity conditions for the logistic maximum likelihood estimator,
\begin{equation}
\sqrt n(\hat\beta-\beta)
=
n^{-1/2}\sum_{i=1}^n\Psi_i(\beta)+o_p(1),
\label{eq:method-ps-expansion}
\end{equation}
where
\begin{equation}
\Psi_i(\beta)
=
-\Omega(\beta)^{-1}
Z_i\{A_i-g(\beta^TZ_i)\},
\label{eq:method-psi}
\end{equation}
and
\[
\Omega(\beta)
=
-E\left[
Z_iZ_i^Tg(\beta^TZ_i)\{1-g(\beta^TZ_i)\}
\right].
\]

For a fixed coefficient vector $b$, let
$\hat\Lambda_k(t,b)$ denote \eqref{eq:method-lambda} evaluated at $b$, and let $\Lambda_k(t,b)$ denote its probability limit, with $\Lambda_k(t,\beta)=\Lambda_k(t)$.
The fixed-propensity-score expansion of
Wei~\citep{Wei2008} gives
\begin{equation}
\sqrt n\{\hat\Lambda_k(t,\beta)-\Lambda_k(t,\beta)\}
=
n^{-1/2}\sum_{i=1}^n\Phi_{ki}(t,\beta)+o_p(1),
\label{eq:method-lambda-fixed}
\end{equation}
where
\begin{equation}
\Phi_{ki}(t,\beta)
=
\int_0^t
\frac{w_{ik}(\beta)}
{r_k^{(0)}(u,\beta)}
\{dN_i(u)-Y_i(u)d\Lambda_k(u,\beta)\},
\label{eq:method-phi}
\end{equation}
and
\[
r_k^{(0)}(t,\beta)
=
E\{Y_i(t)w_{ik}(\beta)\}.
\]

A first-order Taylor expansion of $\hat\Lambda_k(t,b)$
about $b=\beta$, combined with
\eqref{eq:method-ps-expansion} and
\eqref{eq:method-lambda-fixed}, gives
\begin{equation}
\sqrt n\{\hat\Lambda_k(t,\hat\beta)-\Lambda_k(t,\beta)\}
=
n^{-1/2}\sum_{i=1}^n
\left\{
\Phi_{ki}(t,\beta)
+
\dot\Lambda_k(t,\beta)^T\Psi_i(\beta)
\right\}
+o_p(1),
\label{eq:method-lambda-total-if}
\end{equation}
where
\[
\dot\Lambda_k(t,\beta)
=
\left.
\frac{\partial\Lambda_k(t,b)}{\partial b}
\right|_{b=\beta}.
\]
The derivative is taken as a column vector. Here $\Phi_{ki}(t,\beta)$ is the fixed-propensity-score contribution, whereas
$\dot\Lambda_k(t,\beta)^T\Psi_i(\beta)$ is the
propensity-score estimation contribution.

\paragraph{Transformation to log AH.}

Applying the functional delta method to
$\log\eta_k(\tau)=\log\{1-S_k(\tau)\}-\log I_k(\tau)$
as a functional of $\Lambda_k$ yields
\[
\begin{aligned}
\log\hat\eta_k(\tau)-\log\eta_k(\tau)
={}&
-\frac{S_k(\tau)}{S_k(\tau)-1}
\{\hat\Lambda_k(\tau,\hat\beta)-\Lambda_k(\tau,\beta)\}\\
&+
I_k(\tau)^{-1}
\int_0^\tau S_k(u)
\{\hat\Lambda_k(u,\hat\beta)-\Lambda_k(u,\beta)\}\,du
+o_p(n^{-1/2}).
\end{aligned}
\]
Substituting \eqref{eq:method-lambda-total-if} into this
expansion and collecting the terms involving $\Psi_i(\beta)$
gives
\begin{equation}
\sqrt n\{\log\hat\eta_k(\tau)-\log\eta_k(\tau)\}
=
n^{-1/2}\sum_{i=1}^n\ell_{ki}+o_p(1),
\label{eq:method-logah-expansion}
\end{equation}
where
\begin{equation}
\begin{aligned}
\ell_{ki}
={}&
-H_k(\tau,\beta)^T\Psi_i(\beta)
-
\frac{S_k(\tau)}{S_k(\tau)-1}
\Phi_{ki}(\tau,\beta)\\
&+
I_k(\tau)^{-1}
\int_0^\tau
S_k(u)\Phi_{ki}(u,\beta)\,du,
\end{aligned}
\label{eq:method-logah-if}
\end{equation}
with
\begin{equation}
H_k(\tau,\beta)
=
\frac{S_k(\tau)}{S_k(\tau)-1}
\dot\Lambda_k(\tau,\beta)
-
I_k(\tau)^{-1}
\int_0^\tau
S_k(u)\dot\Lambda_k(u,\beta)\,du.
\label{eq:method-Hk}
\end{equation}
The first term in \eqref{eq:method-logah-if} accounts for propensity score estimation, whereas the remaining terms arise from the endpoint event probability and the integrated survival function. 

The detailed score, Taylor, and derivative calculations are provided in the Supporting Information.

\subsection{Variance estimators and confidence intervals}

Since $\eta_k(\tau)=\exp\{\log\eta_k(\tau)\}$,
applying the delta method to
\eqref{eq:method-logah-expansion} gives
\begin{equation}
\sqrt n\{\hat\eta_k(\tau)-\eta_k(\tau)\}
=
n^{-1/2}\sum_{i=1}^n\zeta_{ki}+o_p(1),
\label{eq:method-ah-expansion}
\end{equation}
where
\begin{equation}
\zeta_{ki}
=
\eta_k(\tau)\ell_{ki}.
\label{eq:method-ah-if}
\end{equation}
The influence contributions for $\delta(\tau)$ and
$\theta(\tau)$ are
\[
\zeta_i^{\mathrm{DAH}}
=
\zeta_{1i}-\zeta_{0i},
\qquad
\Xi_i
=
\ell_{1i}-\ell_{0i},
\]
respectively.

Taking between-group differences in
\eqref{eq:method-ah-expansion} and
\eqref{eq:method-logah-expansion} gives the expansions
for $\delta(\tau)$ and $\theta(\tau)$, respectively.
Under the stated conditions, the influence contributions
are iid with mean zero and finite second moments.
The central limit theorem therefore gives
\begin{align*}
\sqrt n\{\hat\eta_k(\tau)-\eta_k(\tau)\}
&\xrightarrow{d}
N\{0,E(\zeta_{ki}^{\,2})\},
\qquad k=0,1,\\
\sqrt n\{\hat\delta(\tau)-\delta(\tau)\}
&\xrightarrow{d}
N\{0,E[(\zeta_i^{\mathrm{DAH}})^2]\},\\
\sqrt n\{\hat\theta(\tau)-\theta(\tau)\}
&\xrightarrow{d}
N\{0,E(\Xi_i^2)\}.
\end{align*}

Replacing unknown population quantities by their empirical counterparts gives $\hat\ell_{ki}$ and
$\hat\zeta_{ki}=\hat\eta_k(\tau)\hat\ell_{ki}$.
The corresponding standard errors for AH, DAH, and log RAH are
\begin{align*}
\widehat{SE}\{\hat\eta_k(\tau)\}
&=
\left\{
n^{-2}\sum_{i=1}^n\hat\zeta_{ki}^{\,2}
\right\}^{1/2},\\
\widehat{SE}\{\hat\delta(\tau)\}
&=
\left\{
n^{-2}\sum_{i=1}^n
(\hat\zeta_{1i}-\hat\zeta_{0i})^2
\right\}^{1/2},\\
\widehat{SE}\{\hat\theta(\tau)\}
&=
\left\{
n^{-2}\sum_{i=1}^n
(\hat\ell_{1i}-\hat\ell_{0i})^2
\right\}^{1/2}.
\end{align*}
The contrast variance estimators retain the covariance between the group-specific contributions, including that induced by the
shared propensity score fit.

At the prespecified $\tau$, pointwise $100(1-\alpha)\%$ Wald confidence intervals for $\eta_k(\tau)$ ($k=0,1$) and $\delta(\tau)$ are constructed using the corresponding estimate plus or minus $z_{1-\alpha/2}$ times its estimated standard error. For $\mathrm{RAH}(\tau)=\exp\{\theta(\tau)\}$, the interval is obtained by exponentiating the endpoints of the Wald interval for $\theta(\tau)$:
\[
\exp\left[
\hat\theta(\tau)
\pm
z_{1-\alpha/2}\widehat{SE}\{\hat\theta(\tau)\}
\right],
\]
where $z_{1-\alpha/2}$ is the corresponding standard normal quantile.

\section{Numerical Studies}
\label{sec:numerical}

We conducted a simulation study to evaluate the bias of the IPTW estimator of log RAH, the accuracy of its analytic standard error, and confidence interval coverage. We used models fitted to data from the CANVAS preference cohort to generate the simulated datasets.

\subsection{CANVAS dataset}

The CANVAS trial (NCT02744092; AFT-28) was a pragmatic effectiveness trial comparing direct oral anticoagulants (DOACs) with low-molecular-weight heparin (LMWH) for preventing recurrent venous thromboembolism (VTE) among cancer patients with an initial VTE event. The trial was conducted across 67 oncology practices in the United States and used a hybrid design with a randomized cohort and a preference cohort. A total of 671 patients consented to randomization and were randomized to receive either DOACs or LMWH. Another 140 patients declined randomization and entered the preference cohort, where they chose either DOACs or LMWH; among these patients, three did not receive the selected treatment. We based the simulations on data from the remaining 137 patients. The primary outcome was recurrent VTE, and major bleeding and death were secondary outcomes. The randomized cohort results have been reported by Schrag et al.~\cite{Schrag2023-ym}.

\subsection{CANVAS model specification}

The data-generating models were fit to overall survival in the CANVAS preference cohort, with death as the event. Follow-up time was measured in months, and the truncation time was fixed at $\tau=6$ months.

Treatment assignment was modeled using logistic regression for the probability of receiving DOACs versus LMWH. Stepwise selection among the candidate baseline covariates retained sex, indwelling central venous catheter, metastatic disease, and bevacizumab use. This selected model was used to generate treatment assignments in the data-generating process (DGP) and served as the propensity score model in Setting 1; it is also consistent with the model used by Xiong et al.~\cite{Xiong2025-bi}.

For the event-time process, two outcome models were fitted on the CANVAS data using treatment group and the selected baseline covariates. Scenario 1 used a Cox proportional hazards model, from which the estimated baseline cumulative hazard and linear predictor were used to generate event times under a proportional hazards data-generating mechanism. Scenario 2 used a log-normal accelerated failure time (AFT) model fitted with the same set of predictors to provide a non-proportional-hazards data-generating mechanism.

The censoring process was handled separately. For independent light and heavy censoring, we used
exponential random censoring times with rates
$\lambda_c=-\log(1-c)/\tau$, where $c=0.10$ and
$0.40$, respectively, and $\tau=6$ months. For covariate-dependent censoring, a Cox model for the censoring time was fitted using the selected baseline covariates, with the censoring indicator defined as one minus the event indicator. The fitted censoring model was then used to generate censoring times through inverse transform sampling.

\begin{table}[htbp]
\centering
\footnotesize
\caption{Models used in the data-generating process (CANVAS preference cohort)}
\label{tab:canvas-dgp-models}
\setlength{\tabcolsep}{4pt}
\begin{tabular}{lcccc}
\hline
 & Treatment model & Death, Scenario 1 & Death, Scenario 2 & Censoring, pattern 3 \\
 & (logistic) & (Cox) & (log-normal AFT) & (Cox) \\
Covariate & OR for DOAC (95\% CI) & HR (95\% CI) & TR (95\% CI) & HR (95\% CI) \\
\hline
Treatment (DOAC vs LMWH) & --- & 0.60 (0.26, 1.37) & 1.40 (0.76, 2.58) & --- \\
Sex (F vs M) & 0.50 (0.20, 1.24) & 1.90 (0.80, 4.48) & 0.67 (0.38, 1.16) & 0.96 (0.65, 1.42) \\
Indwelling CVC (Yes vs No) & 3.32 (1.22, 9.03) & 1.53 (0.61, 3.88) & 0.77 (0.42, 1.41) & 1.05 (0.68, 1.60) \\
Metastases (Yes vs No) & 0.39 (0.14, 1.12) & 4.22 (1.22, 14.55) & 0.41 (0.20, 0.84) & 0.97 (0.65, 1.47) \\
Bevacizumab (Yes vs No) & 0.27 (0.08, 0.94) & 0.58 (0.17, 2.05) & 1.48 (0.62, 3.50) & 1.07 (0.57, 2.01) \\
\hline
\end{tabular}

\vspace{2pt}
\begin{minipage}{\linewidth}
\footnotesize Note. OR $>1$, more likely to receive DOAC; HR $>1$, higher hazard of death (or of censoring); TR $>1$, longer survival. CVC, central venous catheter; OR, odds ratio; HR, hazard ratio; TR, time ratio.
\end{minipage}
\end{table}

The four columns describe different processes, so a covariate's coefficients need not agree across them. For example, the estimated OR for choosing DOACs among patients with versus without an indwelling central venous catheter was 3.32 (95\% CI 1.22 to 9.03). The corresponding HRs for death and censoring were 1.53 (95\% CI 0.61 to 3.88) and 1.05 (95\% CI 0.68 to 1.60), respectively. The Cox and AFT outcome models agree in direction for every covariate (HR $>1$ corresponds to TR $<1$).

\subsection{Data generating process}

Each simulated dataset consists of $n$ independent subjects. For each subject $i = 1,\ldots,n$, we generate $(X_i, A_i, T_i, C_i)$ as follows.

\subsubsection*{Step 1: Covariates}
\noindent
For each subject $i$, we sampled a patient with replacement from the CANVAS preference cohort and used that patient's baseline covariate vector as $X_i$. This preserves the empirical joint distribution of the baseline covariates.

\subsubsection*{Step 2: Treatment assignment}
\noindent
Given $X_i$, treatment assignment $A_i\in\{0,1\}$ was
generated using the fitted logistic treatment model in
Table~\ref{tab:canvas-dgp-models}.

\subsubsection*{Step 3: Event times}

\noindent\textbf{Scenario 1: Proportional hazards.}
Event times were generated from the fitted Cox model.
Let $\Lambda_{\mathrm{base}}(t)$ denote its estimated
baseline cumulative hazard and $m_{\mathrm{PH}}(X_i,A_i)$
its linear predictor. For each subject, we generated
$U_{Ti}\sim\mathrm{Uniform}(0,1)$ and defined $T_i$ as the
smallest grid time $t$ satisfying
\[
\exp\left\{-\Lambda_{\mathrm{base}}(t)
\exp\{m_{\mathrm{PH}}(X_i,A_i)\}\right\}\le U_{Ti}.
\]

\smallskip
\noindent\textbf{Scenario 2: Log-normal accelerated failure time.}
Event times were generated from the fitted log-normal AFT
model, with linear predictor $m_{\mathrm{AFT}}(X_i,A_i)$
and fitted scale parameter $\sigma=1.056$:
\[
\log T_i=m_{\mathrm{AFT}}(X_i,A_i)+\sigma\varepsilon_i,
\qquad \varepsilon_i\sim N(0,1).
\]

\subsubsection*{Step 4: Censoring times}

\noindent\textbf{Censoring patterns 1 and 2: Independent censoring.}
Independent random censoring times were generated as
\[
C_i^*\sim\mathrm{Exp}(\lambda_c),
\qquad
\lambda_c=-\frac{\log(1-c)}{\tau},
\qquad c\in\{0.10,0.40\}.
\]
The exponential draws were capped at the maximum time in the fitted Cox baseline-hazard grid to obtain $C_i$. The values of $c$ specify $P(C_i^*\le\tau)$, not the observed censoring proportion. Administrative censoring was then imposed at $\tau=6$ months.

\smallskip
\noindent\textbf{Censoring pattern 3: Covariate-dependent censoring.}
Censoring times were generated from a Cox model fitted on the CANVAS data. Let $\Lambda_C(t \mid X_i)$ denote the corresponding cumulative hazard function. For each subject $i$, we generated $U_i \sim \mathrm{Uniform}(0,1)$ and defined $C_i$ as the smallest grid time $t$ satisfying
\[
\exp\{-\Lambda_C(t \mid X_i)\} \le U_i.
\]

For both the event-time and censoring-time Cox models, if no grid time satisfied the corresponding inequality, the generated time was set just beyond the maximum observed follow-up time.

\subsubsection*{Step 5: Observed data}
\noindent
For each subject $i$, the observed data were defined as
\[
\tilde{T}_i = \min(T_i, C_i, \tau), \qquad
\Delta_i = \mathbf{1}\{T_i \le C_i,\; T_i \le \tau\},
\]
where $\tau = 6$ is the administrative truncation time. For each configuration, $3{,}000$ independent datasets were generated.

\subsection{DGP quality check}

\begin{figure}[htbp]
    \centering
    \includegraphics[width=0.95\textwidth]{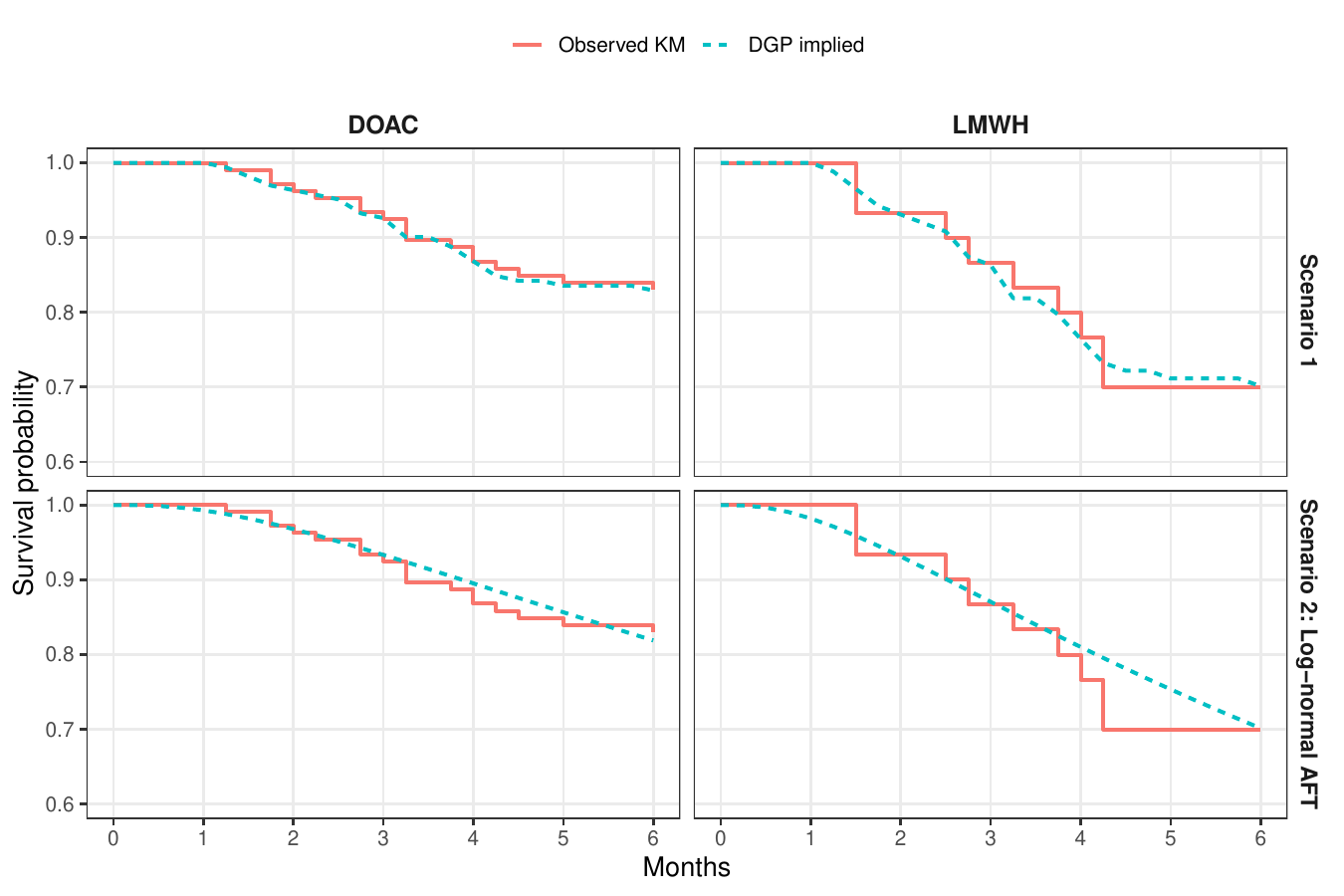}
    \caption{DGP quality check comparing model-implied average survival curves with empirical Kaplan--Meier curves from the CANVAS data. Within each treatment group, both curves are evaluated using the same treatment-specific patient subset.}
    \label{fig:dgp-quality-check}
\end{figure}

For each treatment group, we compared the Kaplan--Meier curve estimated from patients in that group with the average of their model-predicted survival curves. As shown in Figure~\ref{fig:dgp-quality-check}, the DGP-implied survival curves generally followed the empirical Kaplan--Meier curves from the CANVAS data, suggesting that the fitted outcome models captured the main survival patterns in the observed cohort. The largest visible discrepancy occurred for the LMWH group under the log-normal AFT scenario near the end of the six-month window.

\subsection{Estimation and evaluation}

\paragraph{Estimand and ground truth.}
The simulation study focused on inference for log RAH,
\[
\theta=\log\{\eta_1(\tau)\}-\log\{\eta_0(\tau)\}.
\]
For each outcome-generating scenario, the reference value of $\theta$ was computed by g-computation using the fitted outcome model. We assigned each treatment level to all individuals, averaged the model-based survival curves over the empirical covariate distribution, and calculated AH using \eqref{eq:method-ah}. The resulting log-RAH values were approximately $-0.475$ for the proportional hazards scenario and $-0.422$ for the log-normal AFT scenario.

\paragraph{IPTW estimator.}
We considered an estimator based on inverse probability weighting with an analytically derived standard error. For each simulated dataset, a treatment model was fitted using logistic regression to estimate $\Pr(A_i = 1 \mid X_i)$. The estimator and its standard error were then computed using the analytic expressions described in Section~\ref{sec:method}.

\paragraph{Propensity score settings.}
Three propensity score specifications were considered for the IPTW estimator. Setting 1 used the stepwise-selected working covariate set, including sex, indwelling central venous catheter, metastatic disease, and bevacizumab use. Setting 2 augmented this model by additionally including race. Setting 3 used a reduced model obtained by removing sex from the stepwise-selected covariate set. These three settings were used to assess the sensitivity of the analytic standard error and interval coverage to changes in the propensity score model specification. The covariate sets were held fixed across simulation replicates, and the logistic coefficients were re-estimated in each simulated dataset.

\paragraph{Kaplan--Meier (KM) estimator.}
As a reference, we considered an unadjusted estimator based on Kaplan--Meier survival curves. For each dataset, group-specific AHs were estimated by substituting the Kaplan--Meier survival curves into \eqref{eq:method-ah}. The estimate of $\theta$ was obtained by taking the logarithm of the ratio of the two estimated AHs. Inference was conducted on the log scale, with standard errors derived from the confidence interval for the ratio estimator.

\paragraph{Simulation settings.}
The simulation study considered combinations of two outcome-generating scenarios (proportional hazards and log-normal AFT), three censoring mechanisms (independent light censoring, independent heavy censoring, and covariate-dependent censoring), three propensity score settings, and sample sizes $n = 300, 500, 1000$.

\paragraph{Performance metrics.}
Performance was evaluated using relative bias, empirical Monte Carlo standard deviation, average analytic standard error, and coverage of nominal 95\% confidence intervals. Relative bias was defined as
\[
\frac{\bar\theta-\theta}{\theta},
\qquad
\bar\theta=B^{-1}\sum_{r=1}^{B}\hat\theta^{(r)},
\qquad B=3000,
\]
where $\hat\theta^{(r)}$ is the estimate from replicate $r$. Relative bias is reported on the percentage scale in the figures. 

\subsection{Simulation results}

\begin{figure}[htbp]
    \centering
    \includegraphics[width=\textwidth]{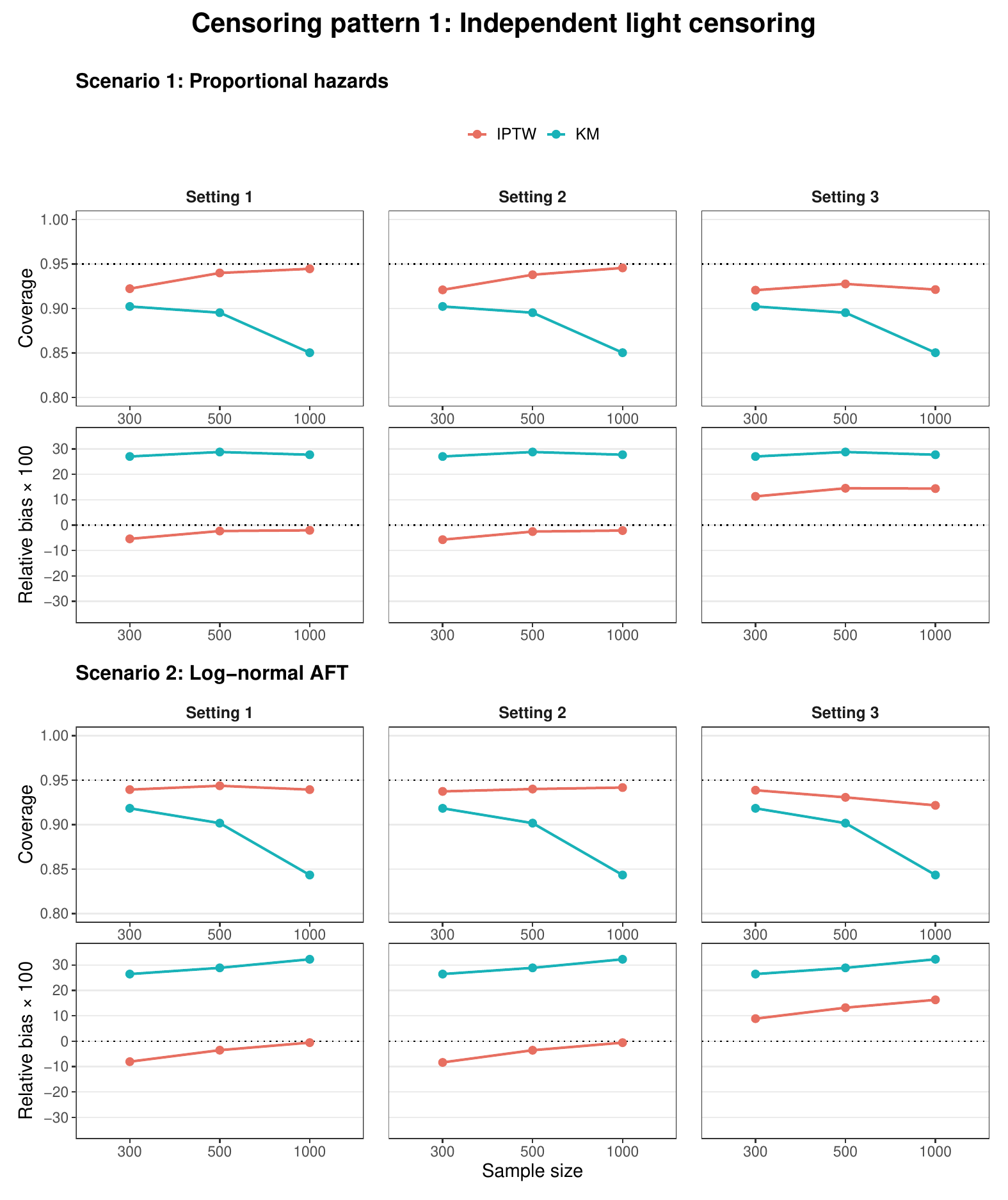}
    \caption{Simulation results for log RAH under censoring pattern 1 (independent light censoring). The upper panels show coverage of nominal 95\% confidence intervals, and the lower panels show relative bias $\times 100$. Results are shown for the proportional hazards and log-normal AFT scenarios across the three propensity score specifications.}
    \label{fig:censor1}
\end{figure}

\begin{figure}[htbp]
    \centering
    \includegraphics[width=\textwidth]{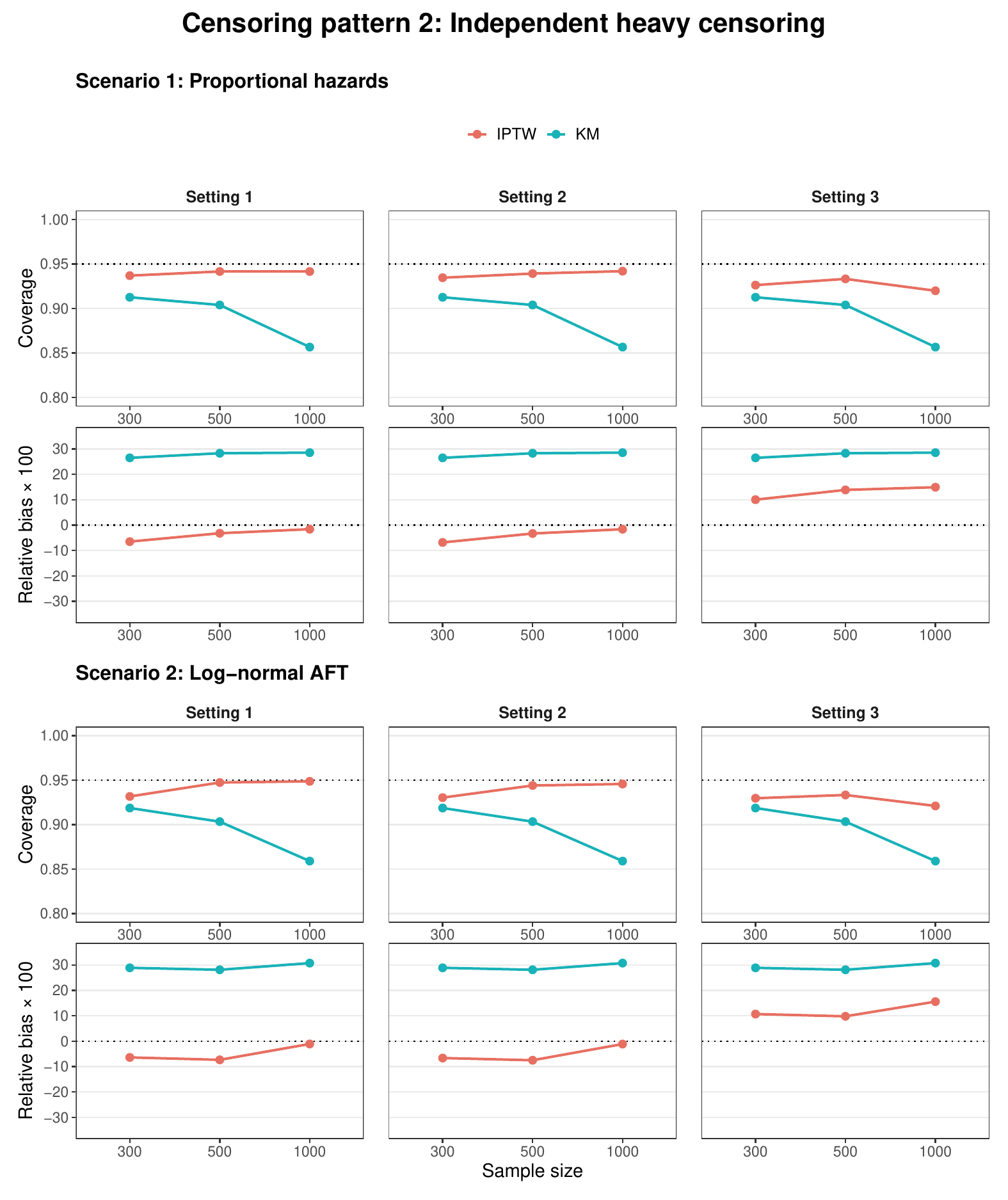}
    \caption{Simulation results for log RAH under censoring pattern 2 (independent heavy censoring). The upper panels show coverage of nominal 95\% confidence intervals, and the lower panels show relative bias $\times 100$. Results are shown for the proportional hazards and log-normal AFT scenarios across the three propensity score specifications.}
    \label{fig:censor2}
\end{figure}

\begin{figure}[htbp]
    \centering
    \includegraphics[width=\textwidth]{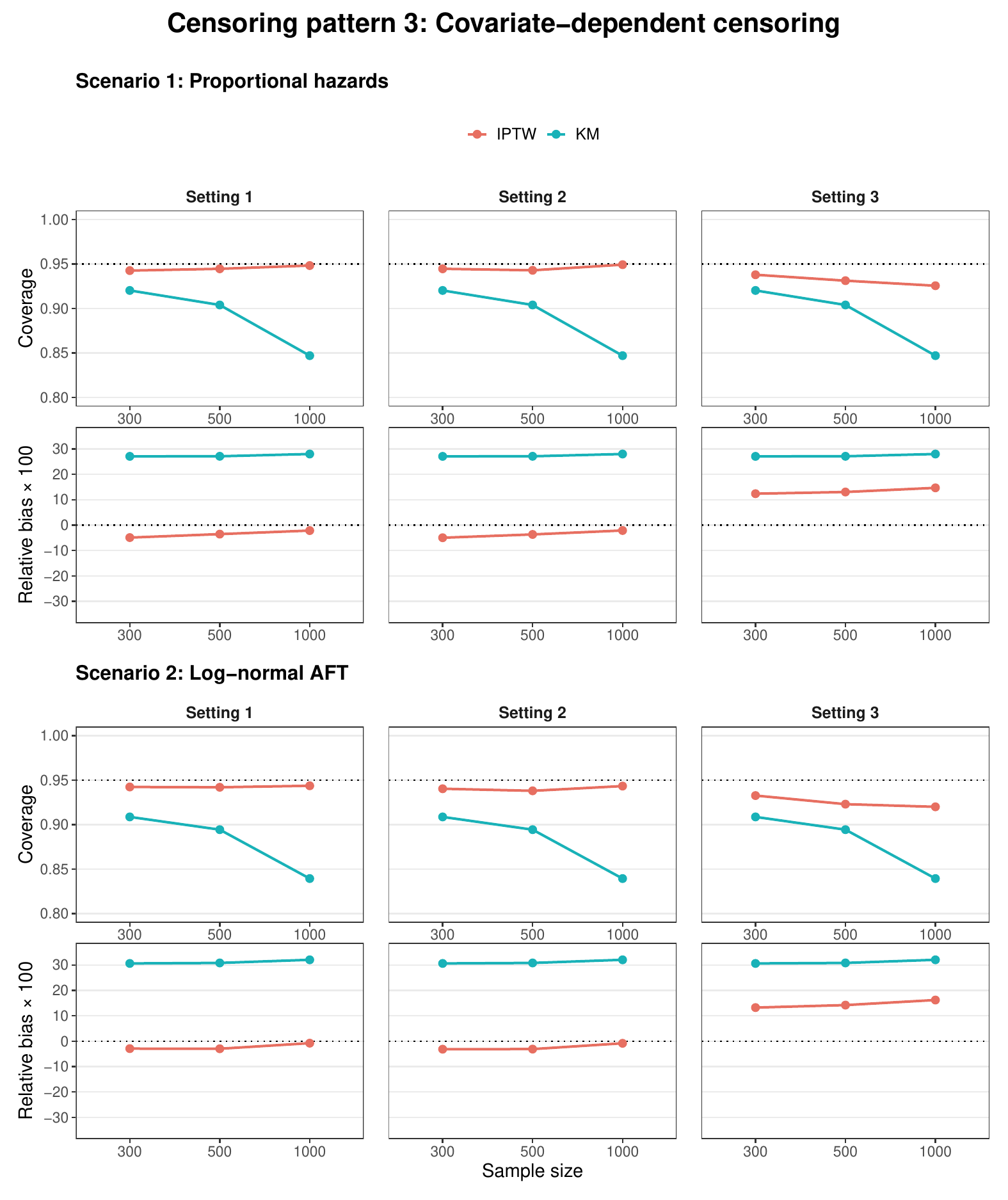}
    \caption{Simulation results for log RAH under censoring pattern 3 (covariate-dependent censoring). The upper panels show coverage of nominal 95\% confidence intervals, and the lower panels show relative bias $\times 100$. Results are shown for the proportional hazards and log-normal AFT scenarios across the three propensity score specifications.}
    \label{fig:censor3}
\end{figure}

Figures~\ref{fig:censor1}--\ref{fig:censor3} summarize the simulation results under the three censoring patterns. For each censoring pattern, the upper panels report coverage of the nominal 95\% confidence intervals and the lower panels report relative bias on the percentage scale. Results are shown separately for the proportional hazards and log-normal AFT scenarios, with the three propensity score specifications displayed across columns. 

Under Settings 1 and 2, which included the
treatment-generating covariates, IPTW estimates of log RAH were biased toward zero, corresponding to negative relative bias. Relative bias ranged from approximately $-8.4\%$ to $-2.9\%$ at $n=300$ and from $-2.2\%$ to $-0.6\%$ at $n=1000$. Coverage ranged from 0.921 to 0.949
across these settings, with some undercoverage at smaller sample sizes.

In Settings 1 and 2, the average analytic standard errors were slightly smaller than the empirical Monte Carlo standard deviations at smaller sample sizes, and agreement improved as sample size increased. The ratio of the average analytic standard error to the empirical standard deviation ranged from approximately 0.90 to 0.97 at $n=300$, from 0.95 to 0.98 at $n=500$, and from 0.96 to 1.00 at $n=1000$. This pattern is consistent with the modest undercoverage observed at smaller sample sizes.

When sex was omitted from the propensity score model in Setting 3, estimates of log RAH were more negative than the target. The corresponding relative bias ranged from approximately 8.9\% to 16.3\%, and coverage ranged from 0.920 to 0.939. The unadjusted Kaplan--Meier estimator showed bias in the same direction, with relative bias of
approximately 26\%--32\% and coverage of 0.839--0.920. These patterns were qualitatively similar across outcome scenarios and censoring mechanisms.

\section{CANVAS preference-cohort application}

We applied the proposed analytic variance estimators to the observed overall survival data from the 137 patients in the CANVAS preference cohort who received their selected treatment. We estimated group-specific AHs, DAH, and RAH at $\tau=6$ months using the IPTW AH estimator described in Section~\ref{sec:method}, and compared 95\% confidence intervals based on analytic and bootstrap standard errors. LMWH served as the reference group.

The propensity score covariates were selected once in the original cohort by bidirectional stepwise selection (Table~\ref{tab:canvas-dgp-models}). The maximum estimated IPTW weight in the original analysis sample was 11.14. 

For bootstrap inference, we drew 300 samples of 137 patients by resampling individuals with replacement, without stratification by treatment. The covariate set was held fixed across resamples, while the logistic model was refitted and the IPTW weights, group-specific AHs, and contrasts were recalculated in each resample. Estimated propensity scores were used without clipping in the original sample and all bootstrap samples. Bootstrap standard errors were calculated as the sample standard deviations of the group-specific AH, DAH, and log-RAH estimates across resamples. Both approaches used Wald intervals centered at the original-sample estimates, on the original scale for AH and DAH and on the log scale for RAH, with the latter interval endpoints exponentiated.

\begin{table}[!htbp]
\centering
\captionsetup{
  width=0.88\textwidth
}
\caption{IPTW estimates of average hazard and its contrasts for overall survival in the CANVAS preference cohort at $\tau=6$ months.}
\label{tab:canvas_iptw_ch}

\begingroup
\small
\setlength{\tabcolsep}{5pt}
\renewcommand{\arraystretch}{1.20}
\def\estci#1#2{\begin{tabular}[c]{@{}c@{}}#1\\[-1pt]{\footnotesize #2}\end{tabular}}

\resizebox{0.88\textwidth}{!}{%
\begin{tabular}{@{}lcccc@{}}
\toprule
Variance estimation
& DOAC (95\% CI)
& LMWH (95\% CI)
& Difference (95\% CI)
& Ratio (95\% CI) \\
\midrule

Analytic
& \estci{0.030}{(0.016 to 0.044)}
& \estci{0.048}{(0.018 to 0.078)}
& \estci{$-0.018$}{($-0.050$ to 0.015)}
& \estci{0.631}{(0.298 to 1.338)} \\

Bootstrap
& \estci{0.030}{(0.016 to 0.045)}
& \estci{0.048}{(0.015 to 0.081)}
& \estci{$-0.018$}{($-0.054$ to 0.019)}
& \estci{0.631}{(0.245 to 1.625)} \\

\bottomrule
\end{tabular}%
}
\endgroup

\vspace{0.15cm}

\begin{minipage}{0.88\textwidth}
\footnotesize
\textit{Note.} IPTW, inverse probability of treatment weighting.
AHs and their difference are expressed in deaths per person-month;
the ratio is dimensionless.
The difference is DOAC minus LMWH, and the ratio is DOAC divided by LMWH.
Both rows use the same point estimates.
\end{minipage}
\end{table}

Table~\ref{tab:canvas_iptw_ch} reports estimated AHs of 0.030 deaths per person-month for DOACs and 0.048 for LMWH. The estimated DAH was $-0.018$ deaths per person-month (analytic 95\% CI, $-0.050$ to 0.015), and the estimated RAH was 0.631 (analytic 95\% CI, 0.298 to 1.338). Analytic confidence intervals were narrower than the corresponding bootstrap intervals, particularly for RAH. These bootstrap results were similar to those reported by Xiong et al.~\cite{Xiong2025-bi} for the IPTW AH estimator (RAH, 0.632; 95\% CI, 0.247 to 1.619). Both approaches yielded confidence intervals containing zero for DAH and one for RAH.

\section{Remarks}

We derived influence functions and asymptotic distributions for IPTW estimates of AH and their treatment contrasts under right censoring. The derivation accounts for estimation of the propensity scores when propagating uncertainty from the weighted cumulative hazard to AH. It also retains the covariance between treatment-specific estimates induced by the shared propensity score fit. The resulting analytic variance estimators provide standard errors and confidence intervals for adjusted event rates and their absolute and relative comparisons over a prespecified follow-up period.

In the CANVAS-based simulations, IPTW estimates of log RAH had less bias when the propensity score model included all treatment-generating covariates than when a covariate was omitted, while the unadjusted estimator showed the largest bias. Under correctly specified propensity score models, bias diminished with increasing sample size, and analytic standard errors showed closer agreement with empirical standard deviations. Confidence interval coverage was generally close to the nominal level, with modest undercoverage accompanying the slight underestimation of variability in smaller samples. These patterns were observed under both proportional hazards and log-normal AFT outcomes.

In the CANVAS preference-cohort application, analytic confidence intervals were narrower than the corresponding bootstrap intervals, and both approaches led to the same conclusion for the treatment comparison. The adjusted AH was lower for DOACs than for LMWH, with the intervals for the treatment contrasts including their null values under both approaches. The analytic procedure obtains standard errors directly from the fitted analysis, avoiding repeated propensity score fitting and survival estimation across bootstrap samples. It thus provides a practical alternative to bootstrap inference for reporting adjusted event rates and treatment comparisons in observational studies with censored outcomes. This method may be useful for design and interpretation of comparative effectiveness studies.

\section*{Supporting Information}
The Supporting Information contains the derivations and computational details for the analytic variance estimators.

\section*{Ethics Statement}
In this study, the retrospective analysis was conducted using previously collected data from the CANVAS trial, and this secondary analysis was approved by the Dana-Farber/Harvard Cancer Center Institutional Review Board (DF/HCC IRB). The study protocol of the CANVAS trial was approved by a centralized institutional review board (Advarra) or by site-specific institutional review boards and was conducted at 67 U.S. member centers of the Alliance for Clinical Trials in Oncology research network. The CANVAS trial was registered at ClinicalTrials.gov (NCT02744092) on April 20, 2016 and conducted in accordance with the Declaration of Helsinki.

\section*{Data Availability Statement}
Program code and data supporting the findings of this study are available from the corresponding author upon reasonable request. 

\section*{Conflicts of Interest}
Dr. Schrag reported a family member with equity in Merck unrelated to the study. Dr. Connors reported receipt of personal fees from Alexion, Bayer, CSL Behring, Janssen, Pfizer, and Regeneron. No other disclosures were reported.

\section*{Funding}
Funding/Support: AFT-28 was funded through a Patient-Centered Outcomes Research Institute (PCORI) Award (CER-1503-29805). All statements in this publication, including its findings, are solely those of the authors and do not necessarily represent the views of the Patient-Centered Outcomes Research Institute (PCORI), its Board of Governors or Methodology Committee.

Role of the Funder/Sponsor: PCORI, the study funder, oversaw research ethics for the study, but had no role in the design and conduct of the study; collection, management, analysis, and interpretation of the data; preparation, review, or approval of the manuscript; or decision to submit the manuscript for publication. The Foundation of the Alliance for Clinical Trials in Oncology, the study sponsor, was responsible for the conduct and management of the study. 

Research reported in this publication was also supported by the National Institute of General Medical Sciences of the National Institutes of Health under award number R01GM152499 (H.U.). The content is solely the responsibility of the authors and does not necessarily represent the official views of the National Institutes of Health.

\clearpage

\setcounter{section}{0}
\setcounter{equation}{0}
\renewcommand{\thesection}{S\arabic{section}}
\renewcommand{\theequation}{S\arabic{equation}}
\renewcommand{\theHsection}{S\arabic{section}}
\renewcommand{\theHequation}{S\arabic{equation}}
\setlength{\emergencystretch}{1em}
\allowdisplaybreaks[1]

\begin{center}
{\Large\bfseries Supporting Information\par}
\vspace{0.55em}
{\large for \par}
{\large \it Average Hazard with Survival Weight in Observational Studies: Analytic Variance Estimation under Inverse Probability of Treatment Weighting \par}

\vspace{0.65em}
Hong Xiong, Xiang Meng, Jean M Connors, Deb Schrag, and Hajime Uno
\end{center}
\vspace{0.5em}

This Supporting Information derives the influence representations in Equations~(7)--(16)
of the main manuscript, starting from the propensity-score equation and
the weighted Nelson--Aalen estimator. We use the notation and assumptions
of Section~2. Equation numbers without an S prefix refer to the main
manuscript. The cumulative-hazard expansions below hold uniformly on
$[0,\tau]$ under the stated regularity conditions.

\section{Propensity-score influence representation}
\label{sec:score}

To obtain Equations~(7)--(8), consider the normalized logistic score and
its Jacobian:
\begin{equation}
\begin{aligned}
S_n(b)&=n^{-1}\sum_{i=1}^n Z_i\{A_i-g(b^TZ_i)\},\\
\dot S_n(b)&=\frac{\partial S_n(b)}{\partial b^T}
=-n^{-1}\sum_{i=1}^n Z_iZ_i^Tg(b^TZ_i)\{1-g(b^TZ_i)\}.
\end{aligned}
\label{eq:score}
\end{equation}
The score equation $S_n(\hat\beta)=0$, the convergence
$\dot S_n(\beta)\xrightarrow{p}\Omega(\beta)$, and a first-order
Taylor expansion give
\[
0=S_n(\beta)+\Omega(\beta)(\hat\beta-\beta)+o_p(n^{-1/2}).
\]
Solving for the coefficient error yields
\begin{equation}
\begin{aligned}
\sqrt n(\hat\beta-\beta)
&=-\Omega(\beta)^{-1}\sqrt n\,S_n(\beta)+o_p(1)\\
&=n^{-1/2}\sum_{i=1}^n
\left[-\Omega(\beta)^{-1}Z_i\{A_i-g(\beta^TZ_i)\}\right]+o_p(1).
\end{aligned}
\label{eq:score-solution}
\end{equation}
The bracketed summand is $\Psi_i(\beta)$ in Equation~(8), establishing
Equation~(7). The minus sign arises because $\Omega(\beta)$ is the
expected score derivative, or negative information matrix.

\section{Cumulative-hazard influence representation}
\label{sec:hazard}

\subsection{Fixed propensity score: from Equation~(5) to Equations~(9)--(10)}

Introduce the empirical and population weighted event means
\[
Q_{kn}(t,b)=n^{-1}\sum_{i=1}^n w_{ik}(b)N_i(t),
\qquad
Q_k(t,b)=E\{w_{ik}(b)N_i(t)\},
\]
and write $r_k^{(0)}(t,b)=E\{w_{ik}(b)Y_i(t)\}$. Equation~(5) and
its probability limit have the ratio form
\begin{equation}
\hat\Lambda_k(t,b)=\int_0^t\frac{dQ_{kn}(u,b)}{R_k^{(0)}(u,b)},
\qquad
\Lambda_k(t,b)=\int_0^t\frac{dQ_k(u,b)}{r_k^{(0)}(u,b)}.
\label{eq:hazard-functional}
\end{equation}
In this subsection, suppress the argument $\beta$ in $Q_{kn}$, $Q_k$,
$R_k^{(0)}$, and $r_k^{(0)}$. Linearizing the numerator and denominator
in \eqref{eq:hazard-functional} gives
\begin{equation}
\begin{aligned}
\hat\Lambda_k(t,\beta)-\Lambda_k(t,\beta)
={}&\int_0^t\frac{d\{Q_{kn}(u)-Q_k(u)\}}{r_k^{(0)}(u)}\\
&-\int_0^t\frac{R_k^{(0)}(u)-r_k^{(0)}(u)}{r_k^{(0)}(u)}
\,d\Lambda_k(u,\beta)+o_p(n^{-1/2}).
\end{aligned}
\label{eq:hazard-ratio-expansion}
\end{equation}
The first term reflects variation in weighted events; the second reflects
variation in the weighted risk set. To combine them, use
$dQ_k(u)=r_k^{(0)}(u)d\Lambda_k(u,\beta)$. For each observation,
the centered numerator terms satisfy
\[
\begin{aligned}
&w_{ik}(\beta)dN_i(u)-dQ_k(u)
-\{w_{ik}(\beta)Y_i(u)-r_k^{(0)}(u)\}d\Lambda_k(u,\beta)\\
&\hspace{2em}=w_{ik}(\beta)\{dN_i(u)-Y_i(u)d\Lambda_k(u,\beta)\}.
\end{aligned}
\]
Substitution into \eqref{eq:hazard-ratio-expansion} therefore yields
\begin{equation}
\hat\Lambda_k(t,\beta)-\Lambda_k(t,\beta)
=\frac1n\sum_{i=1}^n\int_0^t
\frac{w_{ik}(\beta)}{r_k^{(0)}(u,\beta)}
\{dN_i(u)-Y_i(u)d\Lambda_k(u,\beta)\}
+o_p(n^{-1/2}).
\label{eq:fixed-score-if}
\end{equation}
The integral is precisely $\Phi_{ki}(t,\beta)$ in Equation~(10);
multiplication by $\sqrt n$ gives Equation~(9). The same population
identity implies $E\{\Phi_{ki}(t,\beta)\}=0$. All averages use the
total sample size $n$, since the treatment indicators are already included
in $w_{ik}$.

\subsection{Sensitivity to the propensity-score coefficients}

The derivative $\dot\Lambda_k(t,\beta)$ in Equation~(11) measures the
change in the population ratio \eqref{eq:hazard-functional} as the
coefficient vector in the weights varies, with the data-generating
distribution held fixed. Dots below denote column-vector derivatives.
For the logistic weights,
\begin{equation}
\dot w_{i1}(b)=-A_i\exp(-b^TZ_i)Z_i,
\qquad
\dot w_{i0}(b)=(1-A_i)\exp(b^TZ_i)Z_i.
\label{eq:weight-derivatives}
\end{equation}
Consequently,
\[
d\dot Q_k(u,b)=E\{\dot w_{ik}(b)dN_i(u)\},
\qquad
\dot r_k^{(0)}(u,b)=E\{\dot w_{ik}(b)Y_i(u)\}.
\]
Differentiating \eqref{eq:hazard-functional} by the quotient rule gives
\begin{equation}
\begin{aligned}
\dot\Lambda_k(t,b)
&=\int_0^t
\frac{r_k^{(0)}(u,b)\,d\dot Q_k(u,b)
-\dot r_k^{(0)}(u,b)\,dQ_k(u,b)}
{\{r_k^{(0)}(u,b)\}^2}\\
&=\int_0^t
\frac{E\!\left[\dot w_{ik}(b)
\{dN_i(u)-Y_i(u)d\Lambda_k(u,b)\}\right]}
{r_k^{(0)}(u,b)}.
\end{aligned}
\label{eq:population-gradient}
\end{equation}
Evaluating this expression at $b=\beta$ gives the gradient used in
the main manuscript. Its empirical counterpart is given in
Section~\ref{sec:computation}.

\subsection{Estimated propensity score: Equation~(11)}

Decompose the cumulative-hazard error into a fixed-score error and a
change in the fitted weights:
\[
\begin{aligned}
\hat\Lambda_k(t,\hat\beta)-\Lambda_k(t,\beta)
={}&\{\hat\Lambda_k(t,\beta)-\Lambda_k(t,\beta)\}\\
&+\{\hat\Lambda_k(t,\hat\beta)-\hat\Lambda_k(t,\beta)\}.
\end{aligned}
\]
Uniform convergence of the empirical gradient in a neighborhood of $\beta$ and
$\hat\beta-\beta=O_p(n^{-1/2})$ allow the second bracket to be
replaced by $\dot\Lambda_k(t,\beta)^T(\hat\beta-\beta)$ to
first order. Using \eqref{eq:score-solution} and
\eqref{eq:fixed-score-if},
\begin{equation}
\begin{aligned}
\sqrt n\{\hat\Lambda_k(t,\hat\beta)-\Lambda_k(t,\beta)\}
={}&n^{-1/2}\sum_{i=1}^n\Phi_{ki}(t,\beta)\\
&+\dot\Lambda_k(t,\beta)^T
 n^{-1/2}\sum_{i=1}^n\Psi_i(\beta)+o_p(1)\\
={}&n^{-1/2}\sum_{i=1}^n
\{\Phi_{ki}(t,\beta)+\dot\Lambda_k(t,\beta)^T\Psi_i(\beta)\}
+o_p(1).
\end{aligned}
\label{eq:total-hazard-if}
\end{equation}
This establishes Equation~(11), including the contribution from
estimating the propensity score in the same sample.

\section{Log-AH influence representation}
\label{sec:logah}

\subsection{Derivative of the log-AH functional}

We first derive the transformation used between Equations~(11) and~(12).
For a bounded perturbation $h$, consider
$\Lambda_{k,\epsilon}(t)=\Lambda_k(t)+\epsilon h(t)$, and let
$S_{k,\epsilon}$, $I_{k,\epsilon}$, and $\eta_{k,\epsilon}$ denote
the corresponding survival, integrated survival, and AH functionals.
Since $S_{k,\epsilon}(t)=S_k(t)\exp\{-\epsilon h(t)\}$,
\begin{equation}
\begin{aligned}
\left.\frac{d}{d\epsilon}\{1-S_{k,\epsilon}(\tau)\}\right|_{\epsilon=0}
&=S_k(\tau)h(\tau),\\
\left.\frac{d}{d\epsilon}I_{k,\epsilon}(\tau)\right|_{\epsilon=0}
&=-\int_0^\tau S_k(u)h(u)\,du.
\end{aligned}
\label{eq:functional-components}
\end{equation}
Applying the derivative of the logarithm to the numerator and denominator
in Equation~(4) gives the linear map
\begin{equation}
\mathcal D_k[h]
:=\left.\frac{d}{d\epsilon}\log\eta_{k,\epsilon}(\tau)
\right|_{\epsilon=0}
=\frac{S_k(\tau)}{1-S_k(\tau)}h(\tau)
+I_k(\tau)^{-1}\int_0^\tau S_k(u)h(u)\,du.
\label{eq:logah-derivative}
\end{equation}
Both terms have a positive sign: increasing cumulative hazard increases
the endpoint event probability and decreases integrated survival, which
is subtracted on the log scale.

For $a_k(t)=\hat\Lambda_k(t,\hat\beta)-\Lambda_k(t,\beta)$,
the uniform expansion \eqref{eq:total-hazard-if} gives
$\|a_k\|_\infty=O_p(n^{-1/2})$. The conditions
$1-S_k(\tau)>0$ and $I_k(\tau)>0$ ensure that the logarithms are
smooth in a neighborhood of the target. The Taylor remainder is then
$O_p(\|a_k\|_\infty^2)=O_p(n^{-1})$, so
\[
\sqrt n\{\log\hat\eta_k(\tau)-\log\eta_k(\tau)\}
=n^{-1/2}\sum_{i=1}^n
\mathcal D_k[\Phi_{ki}(\cdot,\beta)
+\dot\Lambda_k(\cdot,\beta)^T\Psi_i(\beta)]+o_p(1).
\]

\subsection{Origin of \texorpdfstring{$\ell_{ki}$ and $H_k$}{ell and H}: Equations~(12)--(14)}

Applying \eqref{eq:logah-derivative} separately to the two parts of
the cumulative-hazard influence contribution yields
\begin{equation}
\begin{aligned}
\ell_{ki}
={}&\frac{S_k(\tau)}{1-S_k(\tau)}
\{\Phi_{ki}(\tau,\beta)
+\dot\Lambda_k(\tau,\beta)^T\Psi_i(\beta)\}\\
&+I_k(\tau)^{-1}\int_0^\tau S_k(u)
\{\Phi_{ki}(u,\beta)
+\dot\Lambda_k(u,\beta)^T\Psi_i(\beta)\}\,du\\[3pt]
={}&\frac{S_k(\tau)}{1-S_k(\tau)}\Phi_{ki}(\tau,\beta)
+I_k(\tau)^{-1}\int_0^\tau S_k(u)\Phi_{ki}(u,\beta)\,du\\
&+\underbrace{\left\{
\frac{S_k(\tau)}{1-S_k(\tau)}\dot\Lambda_k(\tau,\beta)
+I_k(\tau)^{-1}\int_0^\tau S_k(u)\dot\Lambda_k(u,\beta)\,du
\right\}^{T}}_{-H_k(\tau,\beta)^T}\Psi_i(\beta).
\end{aligned}
\label{eq:logah-collect}
\end{equation}
The coefficient of $\Psi_i(\beta)$ is $-H_k(\tau,\beta)^T$ because
$S_k(\tau)/\{1-S_k(\tau)\}=-S_k(\tau)/\{S_k(\tau)-1\}$.
Thus the first two terms in the final expression give the fixed-score
contribution, and the bracket identifies $H_k$ as defined in Equation~(14). Together they recover Equation~(13) and the asymptotic representation in Equation~(12).

Equivalently, if $\eta_k(\tau,b)$ denotes the AH functional obtained
from the population curve $\exp\{-\Lambda_k(\cdot,b)\}$, the chain
rule gives
\begin{equation}
\left.\frac{\partial\log\eta_k(\tau,b)}{\partial b}\right|_{b=\beta}
=-H_k(\tau,\beta).
\label{eq:H-gradient}
\end{equation}
Hence $H_k$ is the negative sensitivity of log AH to the coefficients
used in the weights. The integral in \eqref{eq:logah-collect} contains
$\dot\Lambda_k(u,\beta)$ at each time $u$, since integrated survival
depends on the full curve over $[0,\tau]$.

\section{AH, treatment contrasts, and variance}
\label{sec:contrasts}

To obtain Equations~(15)--(16), write
$r_{kn}=\log\hat\eta_k(\tau)-\log\eta_k(\tau)=O_p(n^{-1/2})$.
An ordinary exponential expansion gives
\begin{equation}
\begin{aligned}
\hat\eta_k(\tau)-\eta_k(\tau)
&=\eta_k(\tau)\{\exp(r_{kn})-1\}\\
&=\eta_k(\tau)r_{kn}+O_p(n^{-1})\\
&=n^{-1}\sum_{i=1}^n\eta_k(\tau)\ell_{ki}+o_p(n^{-1/2}).
\end{aligned}
\label{eq:ah-transform}
\end{equation}
The summand is $\zeta_{ki}$ in Equation~(16); multiplying by $\sqrt n$
establishes Equation~(15). Subtracting the expansions for the two
treatment groups gives the DAH contribution
$\eta_1(\tau)\ell_{1i}-\eta_0(\tau)\ell_{0i}$.

For log RAH, the subtraction can be written explicitly as
\begin{equation}
\begin{aligned}
\Xi_i
={}&-\{H_1(\tau,\beta)-H_0(\tau,\beta)\}^T\Psi_i(\beta)\\
&+\frac{S_1(\tau)}{1-S_1(\tau)}\Phi_{1i}(\tau,\beta)
-\frac{S_0(\tau)}{1-S_0(\tau)}\Phi_{0i}(\tau,\beta)\\
&+I_1(\tau)^{-1}\int_0^\tau S_1(u)\Phi_{1i}(u,\beta)\,du
-I_0(\tau)^{-1}\int_0^\tau S_0(u)\Phi_{0i}(u,\beta)\,du.
\end{aligned}
\label{eq:lograh-if}
\end{equation}
This displays how the shared propensity-score fit enters the contrast
through $H_1-H_0$. In particular, the two group contributions cannot
in general be treated as independent:
\begin{equation}
E(\Xi_i^2)
=E(\ell_{1i}^2)+E(\ell_{0i}^2)-2E(\ell_{1i}\ell_{0i}).
\label{eq:contrast-covariance}
\end{equation}
The analogous identity holds for DAH with $\ell_{ki}$ replaced by
$\zeta_{ki}$. Since each estimator error is an average of $n$
mean-zero influence contributions, its asymptotic variance is the
corresponding influence variance divided by $n$. Estimating the latter
by its empirical second moment supplies the $n^{-2}$ factor in
Section~2.4. Squaring each subject's between-group difference preserves
the covariance term in \eqref{eq:contrast-covariance}.

\section{Empirical evaluation}
\label{sec:computation}

The preceding derivations also specify the quantities needed for
implementation. Set $\hat\Omega=\dot S_n(\hat\beta)$ in
\eqref{eq:score} and substitute into Equation~(8) to obtain
$\hat\Psi_i$. Differentiating the empirical ratio in
\eqref{eq:hazard-functional} gives
\begin{equation}
\widehat{\dot\Lambda}_k(t,b)
=n^{-1}\sum_{i=1}^n\int_0^t
\frac{\dot w_{ik}(b)R_k^{(0)}(u,b)
-w_{ik}(b)\dot R_k^{(0)}(u,b)}
{\{R_k^{(0)}(u,b)\}^2}\,dN_i(u),
\label{eq:empirical-gradient}
\end{equation}
where $\dot R_k^{(0)}(u,b)=n^{-1}\sum_iY_i(u)\dot w_{ik}(b)$ and
the weight derivatives are given in \eqref{eq:weight-derivatives}.
Evaluate \eqref{eq:empirical-gradient} at $b=\hat\beta$.

Let $0<t_1<\cdots<t_m\le\tau$ be the distinct observed event times,
with $t_0=0$ and $t_{m+1}=\tau$. The empirical version of
Equation~(10) is
\begin{equation}
\hat\Phi_{ki}(t)
=\sum_{\substack{1\le j\le m\\t_j\le t}}
\frac{w_{ik}(\hat\beta)}{R_k^{(0)}(t_j,\hat\beta)}
\{dN_i(t_j)-Y_i(t_j)d\hat\Lambda_k(t_j,\hat\beta)\},
\label{eq:phi-plugin}
\end{equation}
where $dN_i(t_j)$ and $d\hat\Lambda_k(t_j,\hat\beta)$ denote
jumps, with all events at a tied time included together. The ordinary
time integrals are evaluated exactly by
\begin{equation}
\int_0^\tau\hat S_k(u)f(u)\,du
=\sum_{j=0}^m(t_{j+1}-t_j)\hat S_k(t_j)f(t_j),
\label{eq:step-integral}
\end{equation}
for $f(u)=1$, $\hat\Phi_{ki}(u)$, or
$\widehat{\dot\Lambda}_k(u,\hat\beta)$, using values immediately
after each jump. Initially, $\hat S_k(0)=1$ and the influence and
gradient processes are zero. An event at $\tau$ affects endpoint
quantities and has a following interval of length zero.

Substitution into Equations~(13)--(14) and~(16) gives
$\hat\ell_{ki}$ and $\hat\zeta_{ki}$. The fitted score equation
implies $\sum_i\hat\Psi_i=0$; similarly, the weighted
Nelson--Aalen identity gives $\sum_i\hat\Phi_{ki}(t)=0$.
Thus these empirical influence contributions have mean zero, up to
numerical error, explaining the uncentered second moments used in
Section~2.4.

\end{document}